\documentclass[aps,pre,twocolumn,superscriptaddress]{revtex4-2}

\usepackage{amsmath}
\usepackage{amssymb}
\usepackage{graphicx}
\usepackage{subfig}
\usepackage{xcolor}
\usepackage{booktabs}
\usepackage{lmodern}
\usepackage{microtype}
\usepackage{xurl}
\usepackage[colorlinks=true,citecolor=blue,urlcolor=blue,linkcolor=blue]{hyperref}

\usepackage{amsthm}

\theoremstyle{definition}

\begin{document}

\title{Canonical phase-space formulation of epidemic dynamics}

\author{A.~Lachgar}
\email{a.lachgar@uae.ac.ma}
\affiliation{Condensed Matter Group, Department of Physics, Faculty of Science, Abdelmalek Essa\^{a}di University,
  B.P.\ 2121, T\'{e}touan, Morocco}

\author{M.~Essouifi}
\email{essouifi@gmail.com}
\affiliation{Condensed Matter Group, Department of Physics, Faculty of Science, Abdelmalek Essa\^{a}di University,
  B.P.\ 2121, T\'{e}touan, Morocco}

\author{A.~Achahbar}
\email{acfettah@gmail.com}
\affiliation{Condensed Matter Group, Department of Physics, Faculty of Science, Abdelmalek Essa\^{a}di University,
  B.P.\ 2121, T\'{e}touan, Morocco}

\author{J.~El~Khamkhami}
\email{jamalelkhamkhami@gmail.com}
\affiliation{Condensed Matter Group, Department of Physics, Faculty of Science, Abdelmalek Essa\^{a}di University,
  B.P.\ 2121, T\'{e}touan, Morocco}

\begin{abstract}
	We develop a phase-space formulation of epidemic dynamics based on 
	the two most directly accessible epidemic observables: the proportion 
	of newly confirmed cases $\varphi$ and its accumulation $\Phi$. 
	Expressing the SIS and SIR dynamics entirely through these two 
	quantities, we show that $\Phi$ and the normalized growth rate 
	$\phi = \varphi/\gamma$ emerge naturally as canonical conjugate 
	variables, with $\Phi$ acting as a generalized coordinate and $\phi$ 
	as its conjugate momentum with effective mass $1/\gamma$. Epidemic 
	trajectories then evolve along constant-Hamiltonian contours, in 
	direct analogy with energy-conserving orbits in classical mechanics. 
	This geometric structure yields a concrete result: the inequality 
	$(\beta - \gamma) \leq 1/\Delta t$ arises as a structural constraint imposed 
	by discrete-time reporting, not as a dynamical threshold. Analysis 
	of COVID-19 and H1N1 data confirms this interpretation --- COVID-19 
	spreads near the boundary of this inequality, explaining the large 
	discrepancies observed in early $R_0$ estimates, while H1N1 lies 
	well within it. This framework makes the full apparatus of Hamiltonian 
	mechanics directly available for the analysis of infectious disease 
	dynamics, and this canonical correspondence opens a systematic, 
	model-independent route to applying classical mechanics tools to 
	epidemic data analysis.
\end{abstract}


\maketitle

\section*{Introduction}

Epidemic outbreaks pose a fundamental challenge to quantitative modeling: key
epidemiological decisions must be taken precisely when the available data are
incomplete, noisy, and temporally coarse. During the early stages of an
outbreak, the true number of infections is largely unknown, initial conditions
are poorly constrained, and reported case counts reflect only a partial and
delayed observation of the underlying dynamics. These structural limitations
strongly affect parameter inference and explain why small modeling differences
can lead to widely divergent predictions.

The COVID-19 pandemic has brought these issues into sharp focus. Since the
emergence of SARS-CoV-2 in late 2019, a large number of mathematical models
have been developed to inform public health policies, including social
distancing and nonpharmaceutical
interventions~\cite{Giulia,flaxman2020estimating,Adam,Kucharski,Hellewell}.
While these models played a central role in pandemic response, their
predictions often displayed substantial variability. Detailed retrospective
analyses revealed, for instance, that widely used forecasting models predicted
next-day mortality outside their nominal confidence intervals in a large
fraction of cases~\cite{Marchant}, while different modeling groups frequently
reported sharply inconsistent forecasts~\cite{Bui}. Such discrepancies fueled
public skepticism and highlighted intrinsic methodological limitations rather
than isolated modeling failures.

A major source of uncertainty arises from the limited observability of
epidemic states. Reported case counts capture only infections confirmed through
testing, while a significant fraction of infections remains asymptomatic or
undetected. For COVID-19, the asymptomatic proportion is estimated to be of
order 20\%~\cite{Buitrago}. Moreover, retrospective studies indicate that
SARS-CoV-2 circulated weeks or months before the first officially reported
cases. In Italy, antibodies have been detected in samples collected as early as
September 2019~\cite{Apolone}, while evidence from France suggests viral
circulation in December 2019~\cite{Deslandes}. This hidden propagation phase
introduces large uncertainties in model initialization and directly impacts the
estimation of key epidemiological parameters~\cite{Dhar}.

Similar challenges were already present during earlier outbreaks, including the
2009 H1N1 influenza pandemic. Differences in incubation periods, infectiousness
profiles, and recovery times complicate direct model comparison across diseases.
Clinical studies indicate that most H1N1 patients recover within five to seven
days, with peak viral shedding occurring within the first few days after
infection~\cite{dawood2009novel,cao2009clinical}. These features further
illustrate how temporal resolution and reporting conventions can affect the
reliability of standard compartmental descriptions.

Classical compartmental models---such as SIS, SIR, SEIR, and their
variants---have long constituted the backbone of infectious disease modeling
since the seminal work of Kermack and
McKendrick~\cite{kermack1927contribution,hethcote2000mathematics,anderson1992infectious,keeling2011modeling}.
Despite their conceptual clarity, these models remain intrinsically sensitive
to uncertain initial conditions and rely on latent compartments that are not
directly observable in real time. A broad range of methodological extensions
has been developed to mitigate these limitations, including data
assimilation~\cite{shaman2012forecasting,fang2021data}, stochastic
modeling~\cite{allen2008introduction,hu2021stochastic}, Bayesian
inference~\cite{flaxman2020estimating,liu2020reproductive}, and agent-based
approaches~\cite{hunter2018openabm,hinch2021openabm}. While powerful, these
techniques often require substantial computational resources or strong prior
assumptions, limiting their transparency and practical deployment during
rapidly evolving outbreaks.

In parallel, phase-space methods have been intermittently explored in epidemic
modeling~\cite{earn2000simple,mabrouk2011nonlinear,worden2017,harding2020phase,alves2022quantifying,merlo2024analysing}.
These studies have provided valuable qualitative insights into epidemic
dynamics, including the stability of disease-free equilibria, the emergence of
oscillatory outbreaks, and the role of nonlinear
bifurcations~\cite{tian2021,gao2021,li2013}. However, they have
typically focused on idealized parameter regimes, qualitative phase portraits,
or synthetic datasets, with limited analytical tractability and scarce
confrontation with large-scale, noisy empirical observations. More recently,
Nakamura and Martinez showed that the mean and variance of the stochastic SIS
model satisfy Hamilton's equations, with conjugate variables
$(\langle\rho\rangle, 1/\sigma)$~\cite{nakamura2019hamiltonian}, and
Ballesteros et al.\ extended Hamiltonian structures to general compartmental
models~\cite{ballesteros2020}. In a complementary direction, Dykman, Mori,
Ross, and Hunt developed Hamiltonian descriptions of stochastic finite-population
reaction systems in the large-fluctuation formulation of master equations~\cite{dykman1994large}.
This formulation describes fluctuation paths in the underlying finite-population
reaction process rather than a direct representation of reported cumulative and
incident epidemic observables.
In particular, most existing approaches do not yield closed-form analytical
relations that are directly applicable to reported epidemiological data, nor do
they explicitly address how uncertainties in initial conditions, discretization
choices, and reporting conventions propagate into inferred epidemiological
indicators. Standard phase portraits often depend strongly on the chosen
compartmental structure, Hamiltonian formulations rely on model-specific
conservation laws and Poisson structures, and analyses usually emphasize
instantaneous compartment values rather than cumulative epidemic measures. As a
result, extracting universal, directly observable features that remain robust
across different epidemic models and data-reporting practices remains a
significant challenge for real-time epidemic analysis.

In this work, we introduce a phase-space formulation of epidemic dynamics
inspired by classical mechanics. The approach emerges naturally from the
analysis of SIS and SIR models but relies only on generic features of epidemic
processes. We construct a two-dimensional phase space in terms of the
cumulative proportion of confirmed cases, $\Phi$, and its associated
momentum-like variable, $\phi$, derived from confirmed cases. This
representation recasts epidemic evolution as autonomous trajectories governed
by intrinsic relationships between observable quantities, eliminating explicit
time dependence. Crucially, this construction establishes a formal canonical
correspondence between epidemic dynamics and classical Hamiltonian
mechanics---a connection that may not have been derived in a
form involving only directly observable epidemiological quantities.

The resulting framework offers several advantages. It substantially reduces
sensitivity to poorly known initial conditions, avoids reliance on hidden
compartments, and enables closed-form analytical characterization of key
epidemiological features such as peak incidence and final epidemic size.
Crucially, it reveals that apparent bounds on the basic reproduction number
arise as validity conditions of the discrete-time representation commonly used
in reported data, rather than as intrinsic dynamical thresholds. We validate
the proposed approach using empirical COVID-19 and 2009 H1N1 datasets,
demonstrating how fast-spreading epidemics operate near this validity limit,
while slower outbreaks allow for more robust parameter inference.

\subsection*{SIR Model}

The SIR (Susceptible-Infected-Recovered) epidemiological model is a
foundational framework for approaching the dynamics of infectious disease
spread. It divides the population into three compartments: Susceptible (S),
Infected (I), and Recovered (R)
\cite{kermack1927contribution,hethcote2000mathematics,barlow2020accurate,kudryashov2021analytical,harko2014exact,kroger2020analytical}.
A system of coupled nonlinear differential equations describes the
interactions between these compartments:
\begin{equation}
\left\{\begin{aligned}
\frac{dS}{dt}&=-\beta IS \\
\frac{dI}{dt}&=\beta IS-\gamma I \\
\frac{dR}{dt}&=\gamma I
\end{aligned}
\right.
\label{SIR}
\end{equation}
where $\beta$ represents the transmission rate of the infection, and $\gamma$
denotes the recovery rate.

The initial conditions satisfy: $S(0) \in \ ]0,1[$, $I(0) \in \ ]0,1[$,
and $R(0) \in \ [0,1[$. Equation~\eqref{SIR} describes the epidemic dynamics
in the standard deterministic mean-field approximation, assuming a well-mixed
population of constant size. Under this assumption, every susceptible
individual is equally likely to come into contact with any infectious
individual, leading to the mass-action incidence term $\beta SI$. Thus at each
time $t$, $S+I+R=1$, and the population size $N$ is constant. The model
parameters $\beta$ and $\gamma$ are positive constants (see
Table~\ref{tab1} for a complete definition of the parameters).

\begin{table}[!ht]
\centering
\caption{Definition of the main parameters and variables used in the study.}
\begin{tabular}{@{}cp{6cm}@{}}
\toprule
Parameter & Description \\ \midrule
$N$ & Total population size. \\
$S$ & Proportion of susceptible individuals. \\
$I$ & Proportion of infected (and infectious) individuals. \\
$R$ & Proportion of removed individuals. \\
$\varphi$ & Proportion of newly confirmed cases.\\
$\Phi$ & Proportion of cumulative confirmed cases. \\
$\phi$ & Momentum-like variable associated with cumulative confirmed cases.\\
$\beta$ & Infection (transmission) rate. \\
$\gamma$ & Recovery rate. \\
$\mathcal{R}_0$ & Basic reproduction number, equal to $\beta/\gamma$. \\
\bottomrule
\end{tabular}
\label{tab1}
\end{table}

The next step is to find the autonomous equation governing the evolution of the
proportion of newly confirmed cases $\varphi$ as a function of the cumulative
proportion of confirmed cases $\Phi$. To this end, we begin by rewriting $I$
as a function of $S$. From Eq.~\eqref{SIR} we have:
\begin{equation}
\frac{dI}{dS}=\frac{\beta SI-\gamma I}{-\beta IS},
\end{equation}
then $I=-S+\frac{\gamma}{\beta}\ln S+c_1$, where
$c_1=I(t=0)+S({t=0})-\frac{\gamma}{\beta}\ln S(t=0)$, for
$N\longrightarrow\infty$ we have $c_1\longrightarrow 1$, so we get:
\begin{equation}
I=-S+\frac{\gamma}{\beta}\ln S+1.
\label{Is}
\end{equation}
The proportion of newly confirmed cases, $\varphi$, can be simply expressed as
$\varphi=\beta IS$. From this, we deduce that
$\frac{d\Phi}{dt}=-\frac{dS}{dt}$, leading to the relationship $\Phi=-S+c_2$.
Given that $\Phi(0)=-S(0)+c_2=0$, it follows that $c_2=1$. Therefore,
$\Phi=1-S$.

Using Eq.~\eqref{Is}, we find that: $I=\Phi+\frac{\gamma}{\beta}\ln(1-\Phi)$,
then from $\varphi=\beta IS$ we obtain:
\begin{equation}
\varphi=\gamma(1-\Phi)(\mathcal{R}_0\Phi+\ln(1-\Phi)),
\label{dSIR}
\end{equation}
where $\mathcal{R}_0=\beta/\gamma$ is the basic reproduction number under the
well-mixed assumption.

We determine the maximum proportion of newly confirmed cases by solving the
condition
\begin{equation}
\frac{d\varphi}{d\Phi} = 0.
\end{equation}
This yields two possible solutions:
\begin{align}
\Phi_{\varphi = \varphi_{\max}} &=
\begin{cases}
1 + \dfrac{W_{0}\!\left(-2\mathcal{R}_0 e^{-(\mathcal{R}_0 + 1)}\right)}{2\mathcal{R}_0}, \\[8pt]
1 + \dfrac{W_{-1}\!\left(-2\mathcal{R}_0 e^{-(\mathcal{R}_0 + 1)}\right)}{2\mathcal{R}_0},
\end{cases}
\label{pa}
\end{align}
where $W_0$ and $W_{-1}$ denote the principal and lower real branches of the
Lambert $W$ function, respectively.

To identify which branch corresponds to the maximum, we examine the sign of
the second derivative:
\begin{equation}
\frac{d^2 \varphi}{d\Phi^2} = \frac{1}{1 - \Phi} - 2\mathcal{R}_0.
\end{equation}
By substituting both candidate solutions into this expression, we find that the
second derivative is negative for the second branch ($W_{-1}$), indicating a
local maximum. Hence, the value of $\Phi$ at which the newly confirmed cases
reach their maximum is
\begin{equation}
\Phi_{\varphi = \varphi_{\max}} = 1 + \frac{W_{-1}\!\left(-2\mathcal{R}_0 e^{-(\mathcal{R}_0 + 1)}\right)}{2\mathcal{R}_0}.
\end{equation}
Then we obtain:
\begin{widetext}
\begin{equation}
\varphi_{\max} = -\frac{\gamma\, W_{-1}\!\left(-2\mathcal{R}_0\,e^{-(\mathcal{R}_0+1)}\right)}{2\mathcal{R}_0}
\left[
  \mathcal{R}_0\left(1+\frac{W_{-1}\!\left(-2\mathcal{R}_0\,e^{-(\mathcal{R}_0+1)}\right)}{2\mathcal{R}_0}\right)
  +\ln\!\left(-\frac{W_{-1}\!\left(-2\mathcal{R}_0\,e^{-(\mathcal{R}_0+1)}\right)}{2\mathcal{R}_0}\right)
\right].
\label{dmax}
\end{equation}
\end{widetext}

We now derive the expression for the maximum proportion of currently infected
individuals, denoted by $I_{\max}$. At this point, the rate of change of $I$
vanishes, i.e.,
\[
\frac{dI}{dt} = 0,
\]
which implies
\[
S_{I = I_{\max}} = \frac{1}{\mathcal{R}_0}.
\]
Consequently, the corresponding value of $\Phi$ is
\[
\Phi_{I = I_{\max}} = 1 - \frac{1}{\mathcal{R}_0}.
\]
Therefore, the incidence at the peak is given by
\begin{equation}
\varphi_{I = I_{\max}} = \gamma \left( 1 - \frac{1}{\mathcal{R}_0} \big(1 + \ln \mathcal{R}_0 \big) \right).
\end{equation}

An important epidemiological quantity is the maximum number of individuals
requiring intensive care, as its estimation enables health authorities to
anticipate surges in critical care demand and optimize hospital resource
allocation. Given that $\varphi = \beta I S$, we deduce that
\begin{equation}
I_{\max} = 1 - \frac{1}{\mathcal{R}_0} \big(1 + \ln \mathcal{R}_0 \big).
\label{Imax}
\end{equation}
This expression has been previously established in the classical
literature~\cite{kermack1927contribution,hethcote2000mathematics}, further
validating our analytical framework.

In addition, we can determine the final proportion of cumulative confirmed
cases, $\Phi(\infty)$, by solving the condition $\varphi = 0$, which yields a
solution in terms of the Lambert $W$ function:
\begin{align}
\Phi &=
\begin{cases}
1 + \dfrac{W_0\!\left(-\mathcal{R}_0 e^{-\mathcal{R}_0}\right)}{\mathcal{R}_0}, \\[8pt]
1 + \dfrac{W_{-1}\!\left(-\mathcal{R}_0 e^{-\mathcal{R}_0}\right)}{\mathcal{R}_0},
\end{cases}
\end{align}
since $\mathcal{R}_0 \geq 1$, we have
$W_{-1}(-\mathcal{R}_0 e^{-\mathcal{R}_0}) = -\mathcal{R}_0$, which leads to
$\Phi(\infty) = 0$, an invalid result.\footnote{The function $\varphi$ is
strictly decreasing over the interval $[t_{\varphi=\varphi_{\max}}, +\infty]$
since $\varphi_{\max} > 0$ and as $\Phi(t\to +\infty)\equiv \varphi \to 0$,
there exists a unique value of $\Phi \in [t_{\varphi=\varphi_{\max}}, +\infty]$
such that $\varphi|_{t = \infty} = 0$.}
Hence, the valid solution is
\begin{equation}
\Phi(\infty) = 1 + \frac{W_0\!\left(-\mathcal{R}_0 e^{-\mathcal{R}_0}\right)}{\mathcal{R}_0}.
\label{Cmax}
\end{equation}
In the classical SIR model, the final cumulative proportion of infected
individuals equals the total proportion of removed individuals, i.e.,
$\Phi(\infty) = R(\infty)$. Therefore,
\begin{equation}
R(\infty) = 1 + \frac{W_0\!\left(-\mathcal{R}_0 e^{-\mathcal{R}_0}\right)}{\mathcal{R}_0}.
\label{Rmax}
\end{equation}
Equation~\eqref{Rmax} is a well-established result that does not depend on the
specific details of the model structure, as shown in~\cite{neipel2020power}.
It can also be obtained through a probabilistic argument, as discussed
in~\cite{keeling2011modeling}. The derivation of $R(\infty)$ using our
methodology provides strong support for the validity of our approach.

\subsection*{SIS Model}

In contrast, the SIS (Susceptible-Infected-Susceptible) epidemiological model
is used for diseases where individuals do not acquire permanent immunity
postinfection. Consequently, this model involves only two compartments:
Susceptible (S) and Infected (I). Individuals who recover from the infection
can become susceptible again after a certain period. The following system of
coupled nonlinear differential equations governs the dynamics of the SIS
model:
\begin{equation}
\left\{\begin{aligned}
\frac{dS}{dt}&=-\beta IS+\gamma I \\
\frac{dI}{dt}&=\beta IS-\gamma I
\end{aligned}
\right.
\label{SIS}
\end{equation}

As for the SIR model, Eq.~\eqref{SIS} is interpreted as a deterministic
well-mixed mean-field equation. In a finite stochastic SIS population, disease
extinction is the only true absorbing state; the deterministic endemic state is
therefore a metastable state once demographic fluctuations are retained. This
finite-population distinction is not part of the deterministic construction
below, but it is important for delimiting the scope of the phase-space
formulation.

For the SIS model, $\Phi$ is defined by the cumulative infection events, so
$d\Phi/dt=\varphi=\beta SI$. Since $S+I=1$, Eq.~\eqref{SIS} gives
\begin{equation}
\frac{d\Phi}{dS}=\frac{\beta S I}{I(\gamma-\beta S)}
=\frac{\mathcal{R}_0 S}{1-\mathcal{R}_0 S}.
\end{equation}
With $S(0)\to1$ and $\Phi(0)=0$, integration yields
\begin{equation}
\Phi=1-S-\frac{1}{\mathcal{R}_0}
\ln\!\left(\frac{\mathcal{R}_0 S-1}{\mathcal{R}_0-1}\right).
\label{PhiSIS}
\end{equation}
Defining
\begin{equation}
W(\Phi)=W_0\!\left[(\mathcal{R}_0-1)
\exp(\mathcal{R}_0-1-\mathcal{R}_0\Phi)\right],
\label{WSIS}
\end{equation}
where $W_0$ is the principal Lambert function, Eq.~\eqref{PhiSIS}
is inverted as
\begin{equation}
S=\frac{1+W(\Phi)}{\mathcal{R}_0}.
\label{Sd}
\end{equation}
The exact SIS incidence is $\varphi=\beta S(1-S)$. Substituting the expression
for $S(\Phi)$ gives the incidence--accumulation relation
\begin{equation}
\varphi=\gamma\frac{[1+W(\Phi)]
 [\mathcal{R}_0-1-W(\Phi)]}{\mathcal{R}_0}.
\label{dSIS}
\end{equation}

\section*{Emergence of a Canonical Phase Space and the Hamiltonian Deduction}

The central contribution of this section is the establishment of a formal
canonical correspondence between epidemic dynamics and classical Hamiltonian
mechanics. This correspondence emerges naturally from the mathematical structure
of the epidemic equations when expressed in terms of directly observable
quantities. While analogies between physical and biological systems are common
in the literature, a rigorous position-momentum canonical structure derived
exclusively from observable epidemic variables---without reference to unobserved
compartments such as $S$, $I$, or $R$---has likely not been thoroughly
established previously.

The autonomous equations \eqref{dSIR} and \eqref{dSIS} naturally introduce the
quantity
\begin{equation}
\phi = \frac{\varphi}{\gamma}.
\end{equation}
From these equations we identify $\phi = f(\Phi)$, which leads to the variables
$(\Phi,\phi)$. These variables arise directly from the autonomous structure of
the system and define a natural pair of canonical variables in formal
correspondence with classical mechanics. In this correspondence, the factor
$1/\gamma$ plays a role identical to that of the mass $m$ in mechanics, linking
the momentum $\phi$ to the ``velocity'' $\varphi=\Phi'$.

Here $\Phi$ denotes the accumulated number of infected individuals as a
function of time $t$, and the prime denotes differentiation with respect to
time,
\begin{equation}
\Phi'=\frac{d\Phi}{dt}.
\end{equation}
Thus $\Phi$ is analogous to the position variable $q$ in mechanics, while
$\phi=\Phi'/\gamma$ plays the role of the canonical momentum $p$. Each
epidemiological model defines a trajectory in the phase space $(\Phi,\phi)$ of
the form $\phi=f(\Phi)$. For example, in the SIS model,
\begin{equation}
\phi = \frac{[1+W(\Phi)]
 [\mathcal{R}_0-1-W(\Phi)]}{\mathcal{R}_0}.
\end{equation}

Although these relations describe particular solutions, the canonical character
of $(\Phi,\phi)$ follows from the definition $\phi=\Phi'/\gamma$, in exact
formal correspondence with $p=m q'$ in classical mechanics. The relation
$\phi(\Phi)$ alone represents only a one-dimensional trajectory and does not
determine the full canonical structure. The canonical structure resides in the
definition of the variables themselves---just as in Lagrangian mechanics, where
$(q, \dot{q})$ defines the phase space before any specific potential is chosen.

The pair $(\Phi,\phi)$ defines a two-dimensional phase space with volume
element
\begin{equation}
d\Phi \wedge d\phi .
\end{equation}
The associated dynamics satisfies Liouville's theorem. Indeed, the Hamiltonian
equations take the form
\begin{equation}
{\Phi'} = \gamma \phi,
\qquad
{\phi'} = -\frac{\partial V}{\partial \Phi},
\end{equation}
so that the divergence of the phase-space flow is
\begin{equation}
\frac{\partial {\Phi'}}{\partial \Phi}
+
\frac{\partial {\phi'}}{\partial \phi}
=
\frac{\partial (\gamma\phi)}{\partial \Phi}
+
\frac{\partial (-V'(\Phi))}{\partial \phi}
=0.
\end{equation}
Consequently,
\begin{equation}
\frac{d}{dt}\left(d\Phi \wedge d\phi\right)=0,
\end{equation}
which expresses the conservation of the phase-space volume.

This canonical structure allows the epidemic dynamics to be written in
Hamiltonian form. The canonical momentum is
\begin{equation}
\phi = \frac{\Phi'}{\gamma},
\end{equation}
where $\gamma$ is the recovery rate, defining an effective mass
\begin{equation}
m=\frac{1}{\gamma}.
\end{equation}

The kinetic energy is therefore
\begin{equation}
T(\phi)=\frac{1}{2}m(\Phi')^2
= \frac{1}{2}\frac{1}{\gamma}(\gamma\phi)^2
= \frac{\gamma}{2}\phi^2.
\end{equation}

The Hamiltonian can then be written as
\begin{equation}
H(\Phi,\phi)=T(\phi)+V(\Phi)
=\frac{\gamma}{2}\phi^2+V(\Phi),
\end{equation}
where $V(\Phi)$ is an effective potential chosen so that Hamilton's equations
reproduce the epidemic dynamics,
\begin{equation}
{\Phi'}=\frac{\partial H}{\partial\phi}=\gamma\phi,
\qquad
{\phi'}=-\frac{\partial H}{\partial\Phi}
=-\frac{\partial V}{\partial\Phi}.
\end{equation}

From the trajectory relation $\phi(\Phi)$ one obtains
\begin{equation}
{\phi'}=-\frac{\partial V}{\partial\Phi}
\quad\Rightarrow\quad
V(\Phi)=-\gamma\int \phi\frac{d\phi}{d\Phi}\,d\Phi
=-\frac{\gamma}{2}\phi^2,
\end{equation}
up to an additive constant.

Within this $(\Phi,\phi)$ formalism, the SIS and SIR epidemic models therefore
admit a Hamiltonian representation
\begin{equation}
H(\Phi,\phi)=T(\phi)+V(\Phi)=\text{const},
\end{equation}
showing that the Hamiltonian remains constant along the dynamical trajectories.

This formulation implies that the Hamiltonian is conserved along the
trajectory, reflecting a constant of motion in formal correspondence with
energy conservation in classical mechanics. This is natural, as the standard
SIS and SIR models are isolated and closed systems within the adopted
formalism, without external input or loss of the accumulated quantity
represented by $\Phi$.

\begin{figure}[t]
  \centering
  \subfloat[SIS model]{%
    \includegraphics[width=0.5\linewidth]{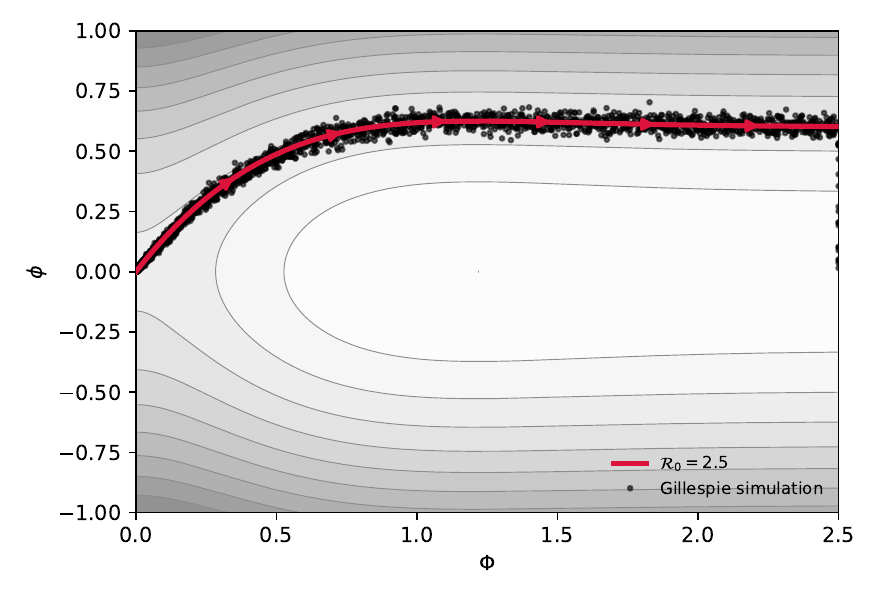}%
    \label{SIS_phase_space}%
  }
  \hfill
  \subfloat[SIR model]{%
    \includegraphics[width=0.5\linewidth]{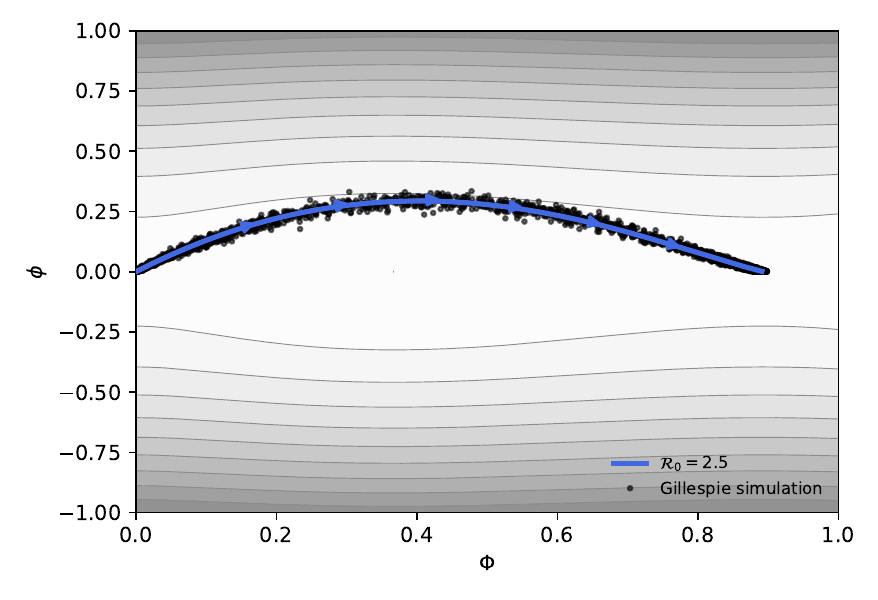}%
    \label{SIR_phase_space}%
  }
  \caption{Canonical phase-space representation of epidemic dynamics in terms
    of the conjugate variables $(\Phi,\phi)$. (a)~SIS model: the red curve
    corresponds to the analytical epidemic trajectory generated by
    Eq.~\eqref{dSIS}, while the gray curves denote constant-Hamiltonian level
    sets defining the underlying canonical structure. (b)~SIR model: the blue
    curve represents the epidemic trajectory governed by Eq.~\eqref{dSIR},
    which is self-limiting and terminates at $\phi=0$. In both panels, black
    circles show raw Gillespie Monte Carlo simulation points for
    $N=2\times10^4$, $I(0)=1$, and 50 realizations.}
  \label{fig:phase_space_models}
\end{figure}

It is important to emphasize the precise nature and scope of this canonical
correspondence. For each fixed value of $\mathcal{R}_0$, the epidemic
trajectory in $(\Phi,\phi)$ space is characterized by a conserved Hamiltonian
$H = T(\phi)+V(\Phi) = \text{const}$, where $T$ and $V$ take the canonical
kinetic-plus-potential form of classical mechanics. The family of trajectories
parametrized by $\mathcal{R}_0$ (illustrated by the gray curves in
Figs.~\ref{SIS_phase_space} and~\ref{SIR_phase_space}) represents the full
geometry of the epidemic phase space, with each curve corresponding to a
distinct dynamical realization of the system. This structure is precisely
analogous to the role of energy levels in classical mechanics: different values
of $\mathcal{R}_0$ select different trajectories within the same canonical
space $(\Phi, \phi)$, just as different initial energies select different
orbits in a mechanical potential. The canonical structure of the
space itself---the pairing $(\Phi,\phi)$ with its kinetic-mass
interpretation---is the same for all trajectories, and constitutes the
fundamental result of this section.

Figures~\ref{SIS_phase_space} and~\ref{SIR_phase_space} illustrate the
canonical phase-space portrait of the SIS and SIR epidemiological models in
terms of the conjugate variables $(\Phi,\phi)$, where $\Phi$ denotes the
cumulative number of confirmed cases and $\phi = \Phi'/\gamma$ is the
associated momentum-like variable. The gray curves represent the full family of
epidemic trajectories parametrized by different values of $\mathcal{R}_0$.
Each gray curve is an individual epidemic trajectory---i.e., a
constant-Hamiltonian contour for its own value of $\mathcal{R}_0$---and
together they reveal the geometric organization of the canonical phase space
across all possible epidemic regimes.

Figure~\ref{SIS_phase_space} shows the analytical SIS epidemic trajectory
$\phi = f(\Phi)$ (red curve) for a fixed value of the basic reproduction
number $\mathcal{R}_0=2.5$, with $\gamma=0.2$ used in the Hamiltonian
normalization. This trajectory describes an endemic regime, in
which the momentum $\phi$ asymptotically approaches a strictly positive
stationary value. The arrows indicate the direction of time evolution,
confirming that the system progresses monotonically toward a persistent endemic
equilibrium while remaining confined to a single Hamiltonian contour.

Figure~\ref{SIR_phase_space} displays the corresponding SIR trajectory (blue
curve), computed with the same parameter values, embedded in the same canonical
phase space.
Although the family of phase-space curves is defined over the entire
$(\Phi,\phi)$ plane, the
SIR orbit explores only a bounded region and terminates at $\phi = 0$,
signaling the extinction of the epidemic. The arrows mark the temporal
progression toward this absorbing state. Taken together, the two figures
underscore that, while the SIS and SIR models share the same canonical
variables and Hamiltonian framework, they give rise to qualitatively distinct
trajectories owing to their different effective potentials: the SIS model
asymptotes to an endemic equilibrium, whereas the SIR model produces a
self-limiting outbreak.

We tested Eqs.~\eqref{dSIR} and~\eqref{dSIS} against Gillespie Monte
Carlo simulations~\cite{gillespie1976general,gillespie1977exact} using
$\mathcal{R}_0=2.5$, $\gamma=0.2$, $N=2\times10^4$, and $I(0)=1$.
Realizations reaching $I=0$ were excluded. The simulations were mapped onto
$\Phi$ and $\phi=\varphi/\gamma$ and compared with the analytical trajectories.
The close overlap of the Monte Carlo points with both curves
provides direct numerical validation and strongly supports the exactness of
the proposed phase-space approach.

\section*{Discrete Differentiation and Reporting Bias}

Epidemiological data are commonly reported in discrete time through a
cumulative observable $\Phi(t)$, while incremental quantities are defined
retrospectively over a reporting interval $\Delta t$ using a backward finite
difference,
\begin{equation}
\Phi(t)=\Phi(t-\Delta t)+\varphi(t)\Delta t.
\end{equation}
Since $\Phi(t)$ is cumulative and non-decreasing, this reporting convention enforces by construction the inequality
\begin{equation}
\Phi(t)\geq \varphi(t)\Delta t,
\end{equation}
independently of the underlying epidemic dynamics.

From equations \eqref{dSIR} and \eqref{dSIS}, we obtain that in the early epidemic phase, where the phase-space dynamics obeys the linear
relation $\varphi=(\beta-\gamma)\Phi$, the above inequality formally translates into an
apparent bound on the model parameters,
\begin{equation}
(\beta-\gamma) \le \frac{1}{\Delta t}.
\end{equation}

This bound does not reflect an intrinsic dynamical limitation but arises
solely from the backward discretization used in data reporting. While such
discretization mainly introduces a one-step temporal delay and has little
impact on short-term forecasting, it can bias the interpretation of local
phase-space relations and, consequently, the determination of dynamical
parameters inferred from early epidemic growth, such as the basic reproduction
number.

The COVID-19 pandemic has underscored the central role of the basic
reproduction number, $\mathcal{R}_0$, in modeling epidemic dynamics and guiding
public health policies. Early estimates from Wuhan, China, placed $\mathcal{R}_0$
in the range
2.2--2.7~\cite{li2020early,read2020eid}, while subsequent studies extended
this interval to
1.2--4.0~\cite{zhou2020preliminary,zhao2020preliminary,liu2020reproductive,lai2020early,singh2020covid}.
Other retrospective analyses reported values as high as
5.7--6.4~\cite{hamner2020high,ho2020social,read2020eid}. These discrepancies
are commonly attributed to differences in data quality, demographic
heterogeneity, and modeling assumptions, particularly during the early stages
of outbreaks when data are limited and noisy. The present analysis highlights
that part of this variability may also originate from structural constraints
induced by discrete-time reporting conventions, which can influence the
geometric interpretation of early epidemic trajectories and the associated
estimation of $\mathcal{R}_0$.

Taking the day as the unit of time, the reporting interval is
$\Delta t=1~\text{day}$ for COVID-19 and $\Delta t=7~\text{days}$ for the
weekly H1N1 data. Since $\beta$ and $\gamma$ are expressed in day$^{-1}$,
the bound $(\beta-\gamma)\leq1/\Delta t$ becomes
$(\beta-\gamma)\leq1~\text{day}^{-1}$ for COVID-19 and
$(\beta-\gamma)\leq1/7~\text{day}^{-1}$ for H1N1.

Within this framework, our empirical phase-space analysis further clarifies the
origin of these uncertainties. For COVID-19 (Fig.~\ref{Covid}), we find that
the early epidemic dynamics is characterized by
\begin{equation}
\Delta t(\beta-\gamma) \simeq 1,
\end{equation}
indicating that the initial growth operates at the edge of the validity domain
of the backward discrete-time formalism. In this regime, epidemic propagation
occurs on a time scale comparable to the reporting resolution, rendering early
estimates of $\mathcal{R}_0$ inherently sensitive to discretization effects.
By contrast, for the H1N1 epidemic we empirically obtain
\begin{equation}
\Delta t(\beta-\gamma) \simeq 0.5,
\end{equation}
which lies well within the validity domain of the discrete-time representation
and allows for a more robust estimation of $\mathcal{R}_0$ from early data.
These contrasting behaviors demonstrate that the inequality derived above does
not define a dynamical threshold, but rather delineates the domain in which
discrete-time inference remains reliable. The phase-space representation
introduced here thus provides a complementary geometric perspective, clarifying
why early reproduction-number estimates can be highly uncertain for
fast-spreading epidemics such as COVID-19, while remaining comparatively well
constrained for slower outbreaks like H1N1.

\section*{Results and Discussion}

The phase-space formulation developed in this work provides a geometric
framework for interpreting epidemic dynamics directly from observable
quantities. By expressing the dynamics in terms of the cumulative number of
cases $\Phi$ and the momentum-like variable $\phi=\Phi'/\gamma$, the epidemic
evolution can be represented as trajectories in a two-dimensional canonical
phase space. This representation highlights structural properties of epidemic
models that are not immediately apparent in their conventional time-dependent
compartmental form.

A central result of this work is the establishment of a formal canonical
correspondence between epidemic dynamics and classical Hamiltonian mechanics.
By expressing epidemic evolution in the variables $(\Phi,\phi)$---cumulative
cases as generalized position and $\phi$ as conjugate momentum---we show that
the SIS and SIR models admit a mechanical
representation in which epidemic trajectories evolve along constant-Hamiltonian
contours, exactly as energy-conserving orbits do in classical mechanics.
Crucially, this correspondence is not imposed by analogy but derived from the
epidemic equations themselves, and involves only quantities that are directly
observable from reported case data. To our knowledge, little previous work has
established such a rigorous canonical mechanical correspondence for epidemic
models in terms of observable variables.

This geometric interpretation provides additional insight into the qualitative
differences between SIS and SIR dynamics. In the SIS case, the epidemic
trajectory approaches a nonzero stationary momentum $\phi$, corresponding to a
persistent endemic equilibrium. By contrast, the SIR trajectory evolves toward
the absorbing state $\phi=0$, reflecting the eventual extinction of the
epidemic. Although both models share the same canonical phase space, their
distinct effective potentials generate fundamentally different trajectories.

Beyond its conceptual implications, the phase-space approach offers practical
advantages for epidemic monitoring. The reduced formulation depends primarily on
the observable incidence $\varphi(t)$, avoiding the need to reconstruct poorly
constrained compartmental variables such as $S$, $I$, and $R$. This property
is particularly useful during the early stages of outbreaks, when limited data
and uncertain initial conditions complicate traditional compartmental modeling.

The analysis also clarifies the interpretation of the inequality
$(\beta-\gamma) \le 1/\Delta t$, equivalently
$\Delta t(\beta-\gamma) \le 1$, which emerges from the discrete-time representation
commonly used in epidemiological reporting. Rather than representing a dynamical
threshold, this condition reflects a structural constraint imposed by backward
finite-difference estimation of daily incidence from cumulative data. When
epidemic growth occurs on a time scale comparable to the reporting interval,
discretization effects can distort the local phase-space relation between
$\Phi$ and $\phi$, leading to biased estimates of dynamical parameters such as
the basic reproduction number.

\begin{figure}[h!]
  \centering
  \includegraphics[scale=0.37]{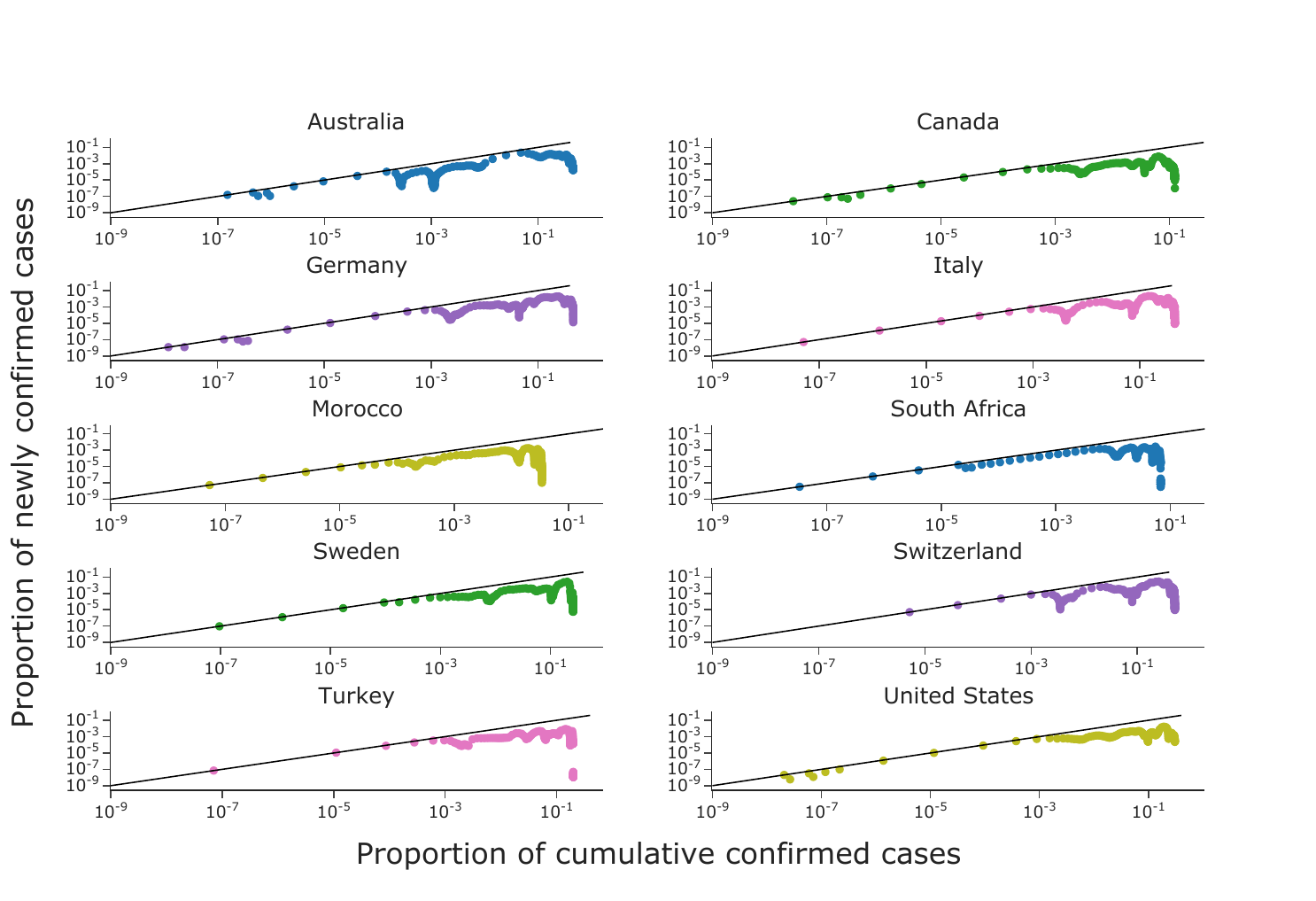}
  \caption{\sloppy Log-log representation of the proportion of daily COVID-19 cases as
    a function of the cumulative proportion of confirmed cases for different
    countries worldwide. Data from Our World in Data~\cite{owid},
    spanning early 2020 to August 2024. The solid line indicates a reference
    slope corresponding to $\Delta t(\beta-\gamma) = 1$, with $\Delta t=1~\text{day}$.}
  \label{Covid}
\end{figure}

The COVID-19 pandemic provides a clear illustration of this 
phenomenon (Fig.~\ref{Covid}). During the early phase of the 
outbreak, the incidence--accumulation relation is approximately
linear, $\varphi\simeq(\beta-\gamma)\Phi$. For COVID-19,
$\Delta t=1~\text{day}$, so the bound is
$(\beta-\gamma)\leq 1~\text{day}^{-1}$. The early-phase reference
coefficient satisfies $\Delta t(\beta-\gamma)\simeq1$, or equivalently
$(\beta-\gamma)\simeq1~\text{day}^{-1}$. This indicates that the epidemic
initially evolved near the boundary of the discrete-time 
constraint, making early estimates of $\mathcal{R}_0$ 
particularly sensitive to reporting resolution. Assuming a 
recovery rate $\gamma=0.1~\text{day}^{-1}$, consistent with 
an average infectious period of 10 days~\cite{li2020early,he2020temporal}, 
this corresponds to an initial $\mathcal{R}_0 \approx 11$.

\begin{figure}[h!]
  \centering
  \includegraphics[scale=0.37]{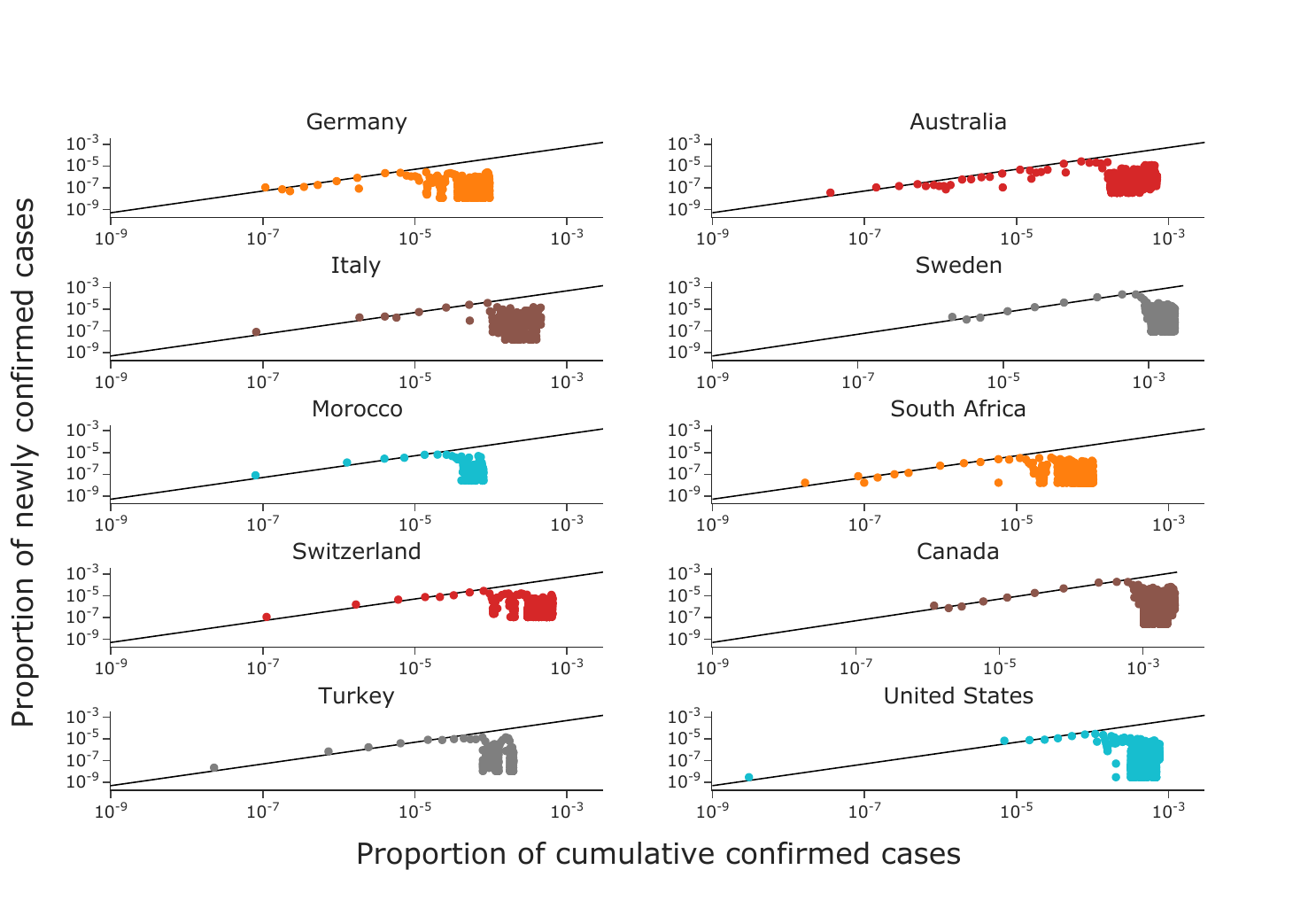}
  \caption{\sloppy Log-log representation of the proportion of weekly Influenza A
    (H1N1) cases as a function of the cumulative proportion of confirmed cases
    across multiple countries. Data from
    Our World in Data~\cite{owid}, covering
    the 2009
    pandemic period. The solid line indicates a reference slope corresponding
    to $\Delta t(\beta-\gamma) = 0.5$, with $\Delta t=7~\text{days}$.}
  \label{H1N1}
\end{figure}

A contrasting behavior is observed for the H1N1 Influenza A pandemic
(Fig.~\ref{H1N1}). For the weekly H1N1 data, $\Delta t=7~\text{days}$,
and the bound is $(\beta-\gamma)\leq 1/7~\text{day}^{-1}$. The reference
relation in Fig.~\ref{H1N1} corresponds to
$\Delta t(\beta-\gamma)\simeq 0.5$, or equivalently
$(\beta-\gamma)\simeq 0.5/7=1/14~\text{day}^{-1}$. Since
$1/14<1/7$, this reference value lies well within the domain of validity of
the discrete-time representation. As a result, the phase-space trajectory is
less affected by discretization artifacts, allowing a more stable inference of
$\mathcal{R}_0$. Clinical studies report recovery times of five to seven
days~\cite{cao2009clinical,dawood2009novel}, corresponding to
$\gamma \approx 0.15$--$0.2~\text{day}^{-1}$. Using
$\mathcal{R}_0=1+(\beta-\gamma)/\gamma$, this gives
$\mathcal{R}_0\simeq 1.36$--$1.48$, or approximately
$\mathcal{R}_0\simeq 1.4$. Published estimates for the early 2009 H1N1
pandemic include $\mathcal{R}_0=1.4$--$1.6$ from early analyses, initial
estimates ranging from $1.2$ to $2.3$ with median $1.5$ in a systematic
review, and $\mathcal{R}_0\simeq1.45$ from an independent analysis of the
early outbreak in India~\cite{fraser2009pandemic,boelle2011transmission,jesan2011india}.
Our estimate is therefore close to, and consistent with, the values widely
reported in the literature.

Taken together, these results demonstrate that the canonical phase-space framework goes beyond a formal analogy: it provides a principled, data-driven approach to epidemic analysis whose full potential remains to be explored.

The empirical phase-space plots were constructed directly from reported case
counts available from Our World in Data~\cite{owid}. For COVID-19, data were obtained from~
\cite{owidcovid}.
We used daily newly confirmed cases and cumulative confirmed cases. For each
country, both quantities were divided by the total population $N$; they
therefore correspond to the vertical variable $\varphi$ and the horizontal
variable $\Phi$, respectively.
For Influenza A (H1N1), data were obtained from~
\cite{owidflu}.
The data consist of weekly newly confirmed cases. These counts were divided by
the total population $N$ to obtain $\varphi$; their cumulative sum, with the
same normalization, gives $\Phi$. For both datasets, entries with nonpositive
values of $\varphi$ or $\Phi$ were excluded because the plots are shown on
logarithmic axes.

\section*{Conclusion}

We have established a formal canonical correspondence between epidemic dynamics
and classical Hamiltonian mechanics---a connection that emerges naturally from
the mathematical structure of the SIS and SIR models, without any prior
assumption of mechanical analogy. The key result is the identification of the
pair $(\Phi,\phi)$, where $\Phi$ is the cumulative proportion of confirmed
cases (generalized position) and $\phi = \Phi'/\gamma$ is its normalized growth
rate (conjugate momentum with effective mass $1/\gamma$), as a canonical phase
space. In this representation, epidemic trajectories follow constant-Hamiltonian
contours of the form $H = T(\phi)+V(\Phi) = \text{const}$, in exact formal
analogy with energy-conserving orbits in classical mechanics.

This canonical formulation offers a compact and transparent interpretation of
epidemic evolution. By eliminating explicit time dependence and reducing the
dimensionality of the governing equations, the phase-space framework provides a
robust description that depends primarily on directly observable quantities.
Key epidemiological features, including the peak of incidence and the asymptotic
progression of an outbreak, can therefore be interpreted geometrically as
properties of trajectories in the $(\Phi,\phi)$ plane.

A further methodological outcome of this work concerns the interpretation of
the inequality $(\beta-\gamma) \le 1/\Delta t$, equivalently
$\Delta t(\beta-\gamma) \le 1$, which arises naturally from the
discrete-time representation used in reported epidemiological data. Rather than
representing a fundamental dynamical threshold, this inequality reflects a
structural constraint introduced by backward finite-difference estimation of
daily incidence from cumulative data. When epidemic growth occurs on a time
scale comparable to the reporting interval, discretization effects can
significantly influence the local phase-space relation between $\Phi$ and
$\phi$, leading to biased estimates of dynamical parameters such as the basic
reproduction number.

The empirical analysis of COVID-19 and H1N1 outbreaks illustrates this effect.
For COVID-19, $\Delta t=1~\text{day}$ and the bound is
$(\beta-\gamma)\leq 1~\text{day}^{-1}$. Early COVID-19 dynamics evolve close to the limit of validity of the
discrete-time representation, making early estimates of $\mathcal{R}_0$
particularly sensitive to reporting resolution. In contrast, the H1N1 pandemic
exhibits a slower initial growth regime that lies well within the validity
domain of the discrete-time formalism. With $\Delta t=7~\text{days}$,
the H1N1 bound is $(\beta-\gamma)\leq 1/7~\text{day}^{-1}$, and the
reference value $\Delta t(\beta-\gamma)\simeq0.5$ gives
$\mathcal{R}_0\simeq1.4$ for the reported recovery-rate range. These
contrasting behaviors indicate that apparent bounds inferred
from early epidemic data may originate from structural features of the data
representation rather than from intrinsic transmission properties.

More broadly, the phase-space perspective used here provides a unified
geometric framework for analyzing epidemic dynamics. By revealing the hidden
Hamiltonian structure of classical compartmental models and distinguishing
intrinsic epidemic behavior from artifacts introduced by discrete-time
reporting, this approach contributes to a deeper theoretical understanding of
data-driven epidemiology and offers a complementary tool for interpreting key
indicators such as the basic reproduction number.

\section*{Data Availability}
The data that support the findings of this study are openly 
available in Our World in Data~\cite{owid}. 
The COVID-19 dataset covers the period from early 2020 to 
August 2024, and the Influenza A (H1N1) dataset covers the 
2009 pandemic period.
\bibliography{Corona_Nuevo}

\end{document}